\documentclass[%
 reprint,
 amsmath,amssymb,
 aps,
floatfix,
]{revtex4-2}

\usepackage[colorlinks=true, citecolor=blue, linkcolor=blue, urlcolor=blue]{hyperref}
\usepackage{graphicx}
\usepackage{dcolumn}
\usepackage{bm}
\usepackage[english]{babel}

\usepackage{tikz}
\usepackage{tikz-3dplot}
\usetikzlibrary{3d, decorations.markings, arrows.meta}

\begin{document}

\preprint{APS/123-QED}

\title{Time-Domain Strong-field Lensing of Background Sources by an Accreting Black Hole}


\author{Ashish Pandita}
\email{phz258141@physics.iitd.ac.in}
\author{Suprit Singh}
\email{suprit@iitd.ac.in}
 
\affiliation{%
 Department of Physics,
 Indian Institute of Technology Delhi, Hauz Khas, New Delhi 110016, India
}%

\date{\today}

\begin{abstract}
We study the lensing of a background source by an incoming-Vaidya black hole and show that astrometric evolution follows mass growth of the hole, but the differential image spacing (DIS) between successive relativistic images does not scale monotonically with the evolving mass of the black hole. Instead, it exhibits a transient spike dictated by the accretion rate and the different coordinate delays of the photons in the dynamical gravitational potential well. While the primary image's magnification is governed by a transient peak in Ricci focusing, the strong-field images experience a temporary demagnification dip that scales directly with the fractional mass growth ($\Delta m$) encountered during their transit. Image positions fix only $M/D_L$, whereas the photometric responses of successive relativistic images are separated in time, independent of the accretion timescale. In principle, this time-domain signature could provide an independent handle on M and hence on $D_L$. Our findings act as the starting point for order-dependent dynamical strong lensing of light from a background source and demonstrate how it can serve as a time-domain probe of the accretion history of foreground black holes.
\end{abstract}

\maketitle
\section{Introduction}
The study of gravitational lensing started from Soldner \cite{jaki_johann_1978}. After General Relativity, the scope of the field broadened with Einstein (\cite{einstein_uber_1911}, \cite{einstein_lens-like_1936}), who first used the equivalence principle to predict lensing during Solar eclipses, and Chwolson, who geometrically speculated the formation of fake double stars \cite{chwolson_uber_nodate}. The studies related to lensing are mainly divided into three regimes: finding image properties, optical appearance of the black hole, and its applications in cosmology. It was Link \cite{link_eclipse_nodate, link_einsteins_1969, link_lunar_1969} who first did the detailed calculations of positions and brightness of lensed images, followed by Darwin \cite{darwin_gravity_1959, darwin_gravity_1961}, who started studying strong lensing in the Schwarzschild case. Idlis and Gridneva \cite{idlis} laid the foundations for weak lensing, but it was known to exist since 1919. Atkinson \cite{atkinson_light_1965} extended these studies to general static spherically symmetric spacetimes. The images obtained in strong lensing were demagnified, and the lens equation at that time was not adequate to study large deflection angles. Fritelli and Newman \cite{frittelli_exact_nodate} obtained an exact equation that solves this difficulty, but it was difficult to use in general.\\
Virbhadra and Ellis \cite{VE, Virbhadra} obtained a lens equation for a Schwarzschild black hole which was easy to use numerically, and works for both the weak and strong regimes. The monograph by Schneider\cite{schneider_gravitational_1992} is a suitable text to understand weak lensing in curved spacetime. Reviews such as Blandford and Narayan \cite{blandford_cosmological_1992}, Refsdal and Surtej \cite{refsdal_gravitational_nodate}, Narayan and Bartelmann \cite{narayan_lectures_1996}, and Wambsganss \cite{wambsganss_gravitational_1998} are a useful read. A more modern approach to lensing is given in a review by Perlick \cite{perlick_r}.  Zeldovich \cite{zeldovich_observations_1964} is credited with starting to apply lensing theory to cosmological scales. Other related works can be seen in \cite{kristian_observations_1966, dyer_distance-redshift_1972, dyer_distance-redshift_1973, kovner, pyne_beyond_1996, ellis_lensing_1998, holz_new_1998, bartelmann_weak_2001, tsupko_black_2020, vagnozzi_horizon-scale_2023, chen_superradiant_2022}. \\
The study of photon spheres and shadows of the Schwarzschild black hole was first studied by Synge \cite{synge_escape_nodate} and Zeldovich and Novikov \cite{novikov}. The shadow of arbitrary spherically symmetric and static black holes was given by Pande and Durgapal in \cite{pande_trapping_1986} (Also see \cite{gralla}, \cite{gralla_shape_2020}). An excellent text on the general properties of photon spheres is given in \cite{claudel_geometry_2001} (For reviews, see \cite{cunha_shadows_2018} and \cite{perlick_calculating_2022}). The evolution of photon spheres and shadows in the  Vaidya metric is discussed in \cite{mishra_understanding_2019} and \cite{Jay}, and the development of a formalism of dynamical photon spheres can be seen in \cite{diaz-guerra_photon_2026, giambo_photon_2026, abdujabbarov_coordinate-independent_2015}. These studies have enabled us to visualize the optical appearance of a collapsing star, or an accreting black hole surrounded by a thin accretion disc (\cite{luminet, liang,  perlick_black_2018, ames_optical_1968, kong_can_2014, kong_gravitational_2015, koga_dynamical_2022}). Coming to the question of how the lensed image (of a far-away source) properties evolve with time, the most recent work in this regard is done by Xing-Yu Yang and others (see \cite{yang_periodic_2026} and the references therein), in the case of an oscillating boson star, proving that the lensing observables in this case are phase-locked to the lens oscillation. \\
A fundamental limitation of static strong-field lensing is a mass–distance degeneracy: position of images constrain only the ratio $M/D_L$ (where M is the black hole mass and $D_L$ is the observer-lens distance), so a black hole of mass $M$ at distance $D_L$ is indistinguishable from one of mass $10M$ at distance $10D_L$. Angular ratios give $M_2/M_1$ independently of $D_L$. The photometric delay between the responses of successive image orders is set by the loop time at the final mass, and the transition widths by the accretion rate. This can provide an alternate way to break this mass-distance degeneracy, as compared to the method given by Bozza and Marcini, for a variable source \cite{bozza2004time}.  \\
In this article, we map the intrinsic features of a dynamical spacetime (an accreting black hole) to physical observables using gravitational lensing of light coming from a distant, slightly off-axis point source, and show how the image properties change with accretion rate and image order \cite{Virbhadra, VE, gralla_black_nodate}. We use geometrized units (G = 1, c = 1) throughout this paper. This paper is organized as follows: In Sec. II, we describe the lens: an accreting black hole modeled by an incoming-Vaidya metric. In Sec. III and IV, we solve the geodesic equations numerically to find the positions and magnifications of images (both weakly and strongly lensed, up to third order) and discuss the dependence of these observables on time and on the order of the images. In the discussion in Sec. V, we summarize the results of our computations and mention the future extensions of our work. We use geometrized units (G = 1, c = 1) throughout this paper. 

\section{Accreting Black Hole}
We model the accretion phase by Vaidya spacetime from an initial mass $M_1$ to a final mass $M_2 (= M_1 + \Delta M)$, producing an average accretion rate $\Gamma (= dm(v)/dv)$ in the range $(v_1, v_2)$, where $v$ is the standard null coordinate. By controlling the accretion rate through the parameter $\Delta M$, we analyze how astrometric image positions, differential image spacings, and photometric curves scale with the accretion rate across different image orders. While astrophysical black holes are embedded in complex accreting environments driven by the angular momentum of infalling matter, our objective here is to isolate the gravitational effect of accretion on traversing null geodesics, and thus, on the properties of lensed images. We develop a proof-of-concept framework by working in an incoming-Vaidya metric, where the required line element takes the form \cite{koga_dynamical_2022}:
\begin{equation}
\begin{aligned}
    ds^2 &= -\left(1- \frac{2m(v)}{r} \right) dv^2 + 2 dvdr + r^2 d\Omega^2 \\[8pt]
    m(v) &=
    \begin{cases}
        M_1 & v \le v_1 \\
        \begin{aligned}
            &M_1 + \frac{1}{2} \Delta M \\
            &\times \left[ 1 - \cos{\left( \pi \frac{v - v_1}{v_2 - v_1} \right)} \right] 
        \end{aligned} & v_1 < v \le v_2 \\
        M_2 & v > v_2
    \end{cases}
\end{aligned}
\label{eq:metric_mass}
\end{equation}
is the chosen mass function ($v_1$ and $v_2$ denote the onset and end of accretion). The spacetime starts as Schwarzschild, undergoes a spherically symmetric accretion, and then again ends up being Schwarzschild. This metric allows us to work entirely in the equatorial plane ($\vartheta = \pi / 2)$ and verify the results of our computations in the static limit. Because the metric is time-dependent, the energy of photons is not constant along the path, and hence the geodesic equations cannot be solved analytically. We numerically solve these equations for the photon trajectories from the observer to the (off-centered) source using backward ray-tracing with $D_L = 500 M_1, D_S = 1500M_1$ at every value of the affine parameter.\\

\begin{figure}[htbp]
    \centering
    \includegraphics[scale=0.08]{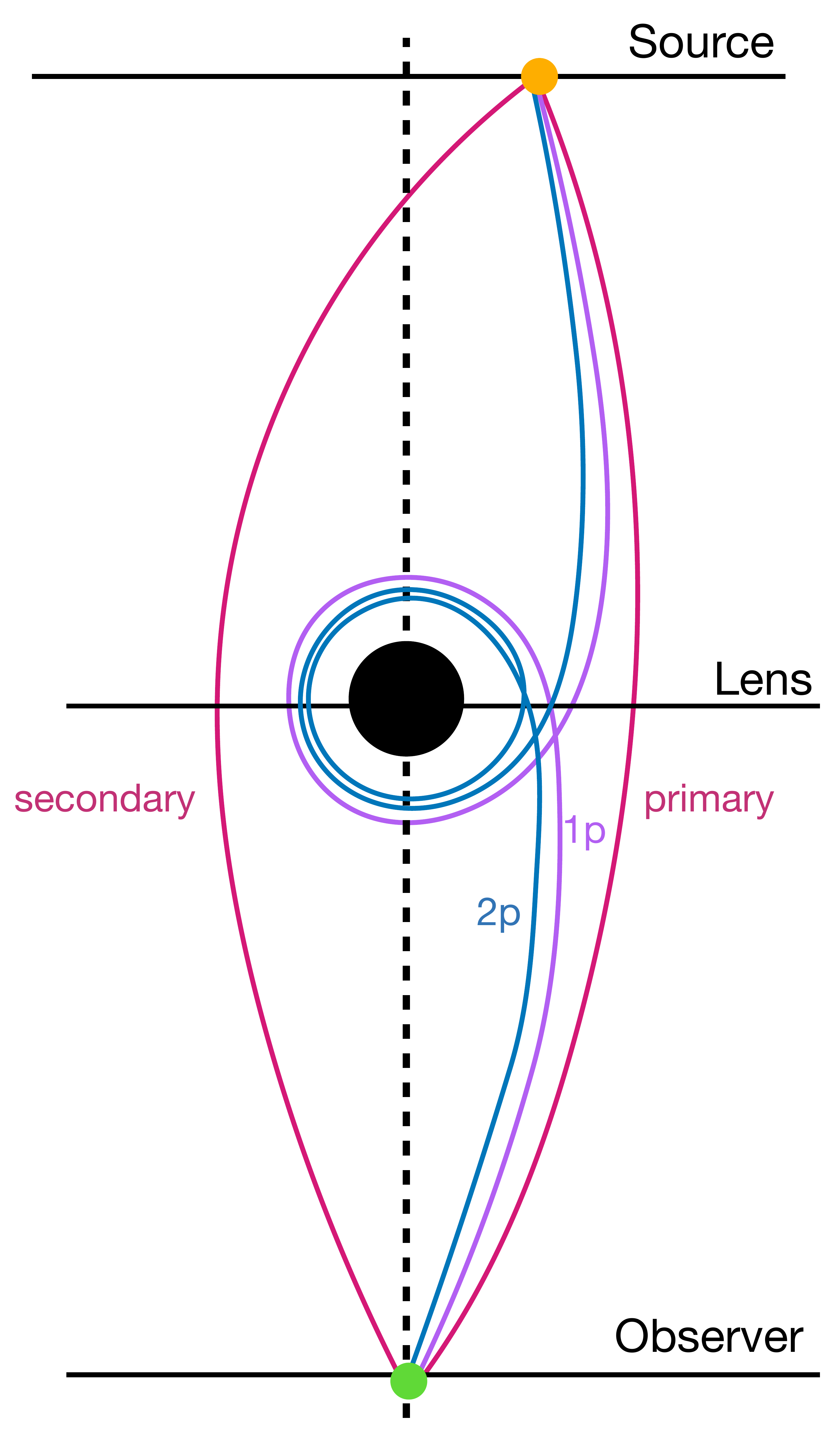}
    \caption{A schematic diagram illustrating our lensing configuration: the trajectories of $n=0$ and $n=1$ light rays (null geodesics) originating from a point source, influenced by a central compact mass, and reaching an observer. Primary and secondary rays correspond to the weak-field region, and $1p, 2p$ correspond to those rays that go around the black hole once and twice, forming images on the same side as that of the source.} 
\end{figure}

\begin{figure*}[htbp]
    \centering
    \includegraphics[width=0.85\textwidth]{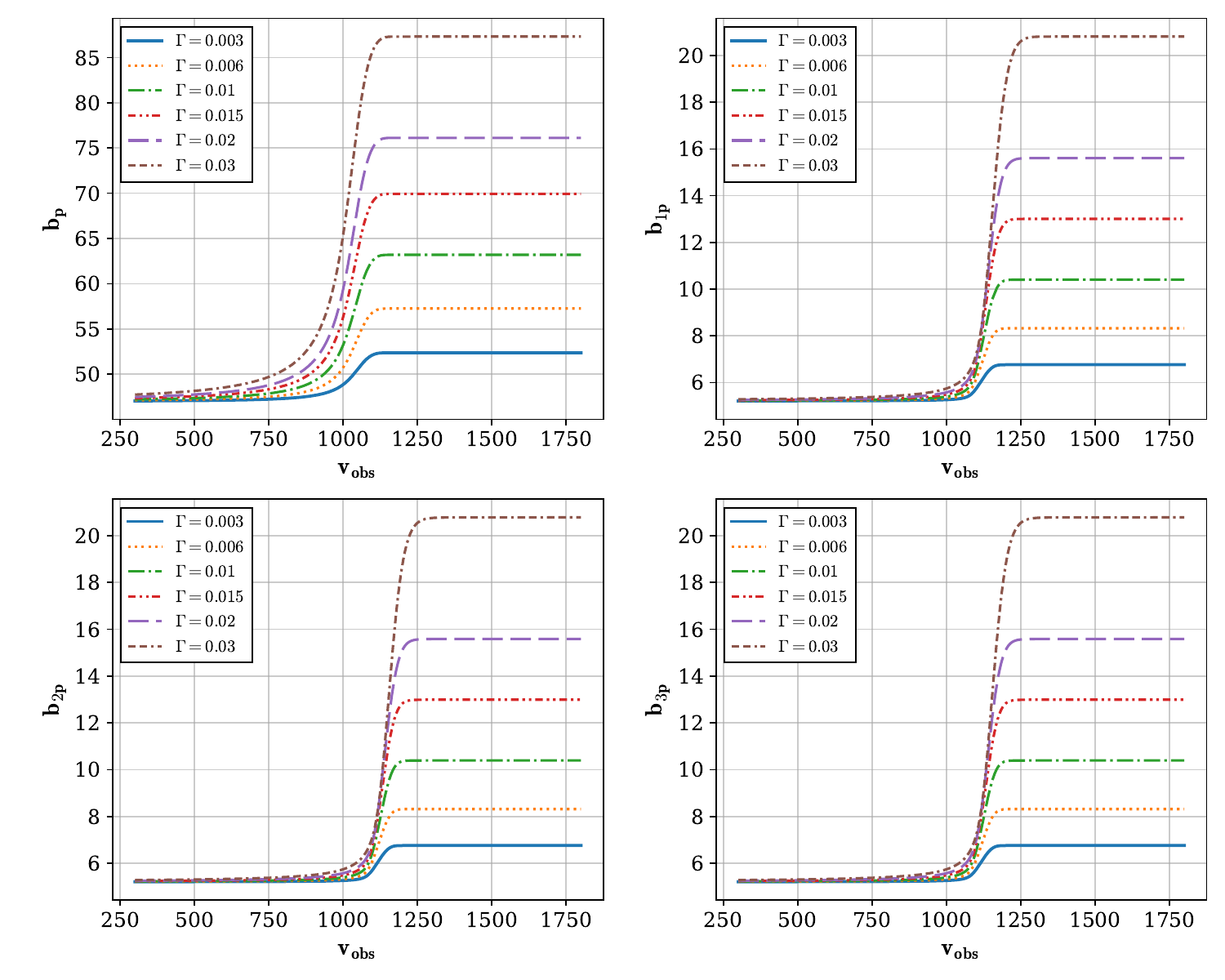}
    \caption{Astrometric evolution of image positions as the black hole mass grows from $M_1$ to $M_2$: Image positions are quantified by the impact parameter $b$, since for an observer located at distance $D_L$, this serves as a direct proxy for the observable angular position on the sky through $b= \theta D_L$. Impact parameter $b$ vs. observer time $v_{\rm obs}$ for the primary and secondary weak-field image ($b_0$, top left) and the first three strong-field relativistic images ($b_1,b_2,b_3$) are shown. The relativistic images transition between the static critical values $3\sqrt3\,M_1$ and $3\sqrt3\,M_2 $. The magnitude of positions increase with the increase in accretion rate and the time at which the change becomes visible is inversely proportional to the rate. }
    \label{fig: image_positions}
\end{figure*}

\begin{figure*}[htbp]
    \centering
    \includegraphics[width=0.85\textwidth]{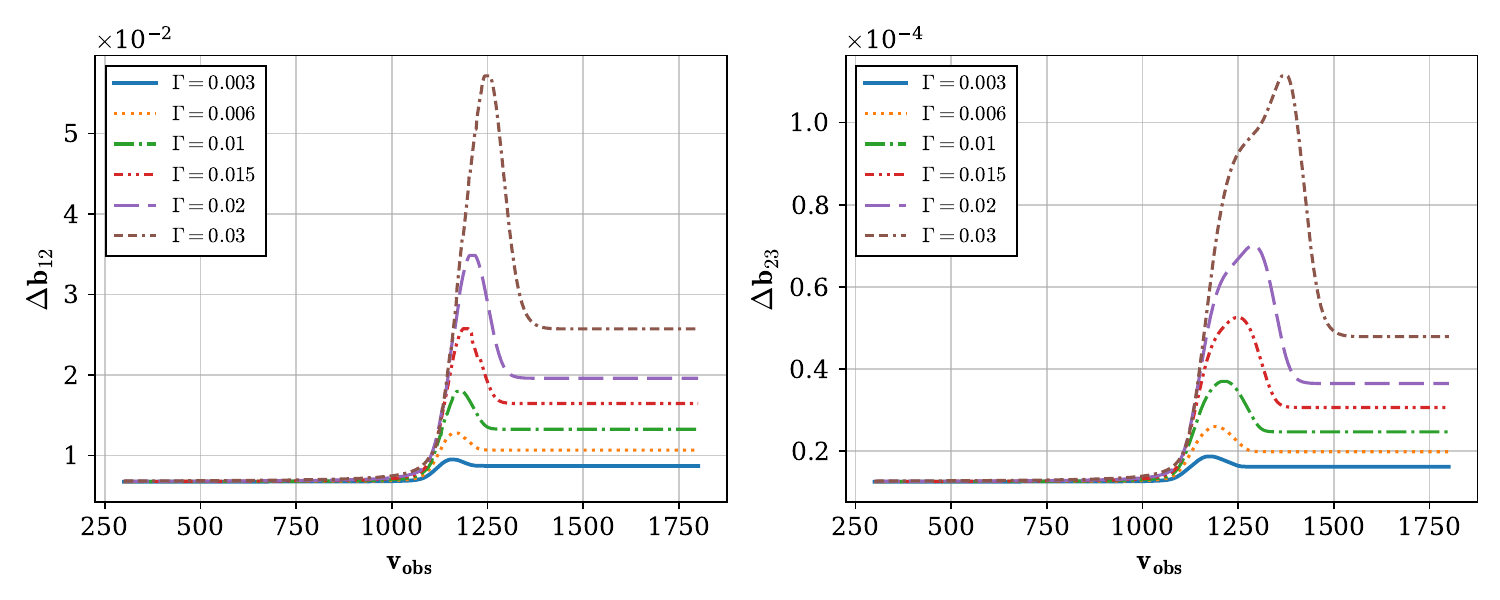}
    \caption{Differential Image Spacing (DIS): $ \Delta b_{n,n+1}= ( b_n- b_{n+1})$ between adjacent relativistic images of order n and n+1, for (n, n+1) = (1,2) and (2,3) as a function of $v_{obs}$ (b in units of $M_1$): The spacing does not increase monotonically with accretion but instead exhibits a transient peak before relaxing to its final static value - a signature of the different histories of two photons in the evolving potential well indicating that differential astrometry of relativistic images is sensitive to the dynamical gravitational potential well. With increasing accretion rate, the magnitude of the peak of DIS increases, and the peak itself shifts to the right.}
    \label{fig: delta_b}
\end{figure*}
\section{Astrometric Motion} The accretion occurs from $v_1$ to $v_2$, but due to the finite speed of light, the effects of accretion will be visible at the location of the observer only after a certain finite time, depending on the accretion rate of the hole (as shown in Figure \ref{fig: image_positions}). A light ray can pass close to the photon sphere and go around the lens once, twice, thrice, or many times (depending on the impact parameter) before reaching the observer. We call the corresponding images as relativistic images, and this number is called the image order. Image positions are quantified by the impact parameter $b$, since for an observer located at distance $D_L$, this serves as a direct proxy for the observable angular position on the sky through $b= \theta D_L$. We use subscript p for primary images. Similarly, subscript np (n = 1, 2, 3, ...) stands for the images of order n on the same side as the primary image. All relativistic rays that correspond to images of a certain order lie between the photon sphere and the primary image (on the same side of the source), and between the photon sphere and the secondary image (on the opposite side of the source). Because of accretion, the radius of the photon sphere keeps on increasing in a spherically symmetric way (\cite{mishra_understanding_2019}, \cite{Jay}), which would indicate that the position of all images, irrespective of the order, will shift outwards (verified in  Figure \ref{fig: image_positions}). A photon traveling in this spacetime faces an initial Schwarzschild configuration, then at some point on its trajectory the accretion starts, and then it again settles down to a Schwarzschild hole. \\
The curves of primary and secondary images start showing accretion signs early, because the impact parameter corresponding to these rays is large, due to which the weak-field photons face the accreting radiation much earlier than the relativistic ones, which are clustered around the critical impact parameter at $3 \sqrt{3}M_1 = 5.196$ (initially). Due to the small impact parameter associated with strong-field rays, the accreting shell takes a longer time to reach these photons as compared to the weak-field ones; this is why they start their outward motion at a much later stage (Figure \ref{fig: image_positions}). The time at which this astrometric shift happens decreases with increasing rate of accretion. There are two key features to be observed regarding the stabilization of the images at late times: First, the weak-field images stabilize earlier  than the relativistic ones, which is expected. Second, the time of stabilization of the relativistic images increases with the image order, a trend which is consistent across all accretion rates. Finally, after accretion has concluded, the relativistic image positions get stabilized at $b \approx 3\sqrt{3}M_2$, which is different for all curves. Although the temporal evolution of relativistic images suggests a uniform trend, analyzing the Differential Image Spacing (DIS) (Figure \ref{fig: delta_b}) exposes a counterintuitive behavior. One may be compelled to think that a second-order image is closer to the black hole as compared to the first-order, so during accretion, $b_{1p}$ will change much faster with time, as compared to $b_{2p}$, but this is not true. The photon corresponding to $b_{2p}$ spent more time in the gravitational potential well as compared to that of $b_{1p}$, but they still reach the observer at the same time, which implies that the $1p$ photon entered the black hole at a later time than the $2p$ photon. Thus, the DIS keeps on increasing initially, but at a particular value of $v_{obs}$, the curve achieves a peak. This is because the $1p$ photon, which has arrived, has faced a black hole of higher mass than the $2p$ photon and this difference in mass manifests as a peak in the curve. The amplitude of the DIS peaks increase with the rate of accretion rate of the black hole. When accretion is almost over, the $1p$ photon has almost reached its stable position, and $b_{2p}$ increases due to the higher central mass, and the DIS decreases. Finally, when both these photons travel through the static Schwarzschild configuration, there is no change in the DIS.\\

\begin{figure*}[htbp]
    \centering
    \includegraphics[width=0.85\textwidth]{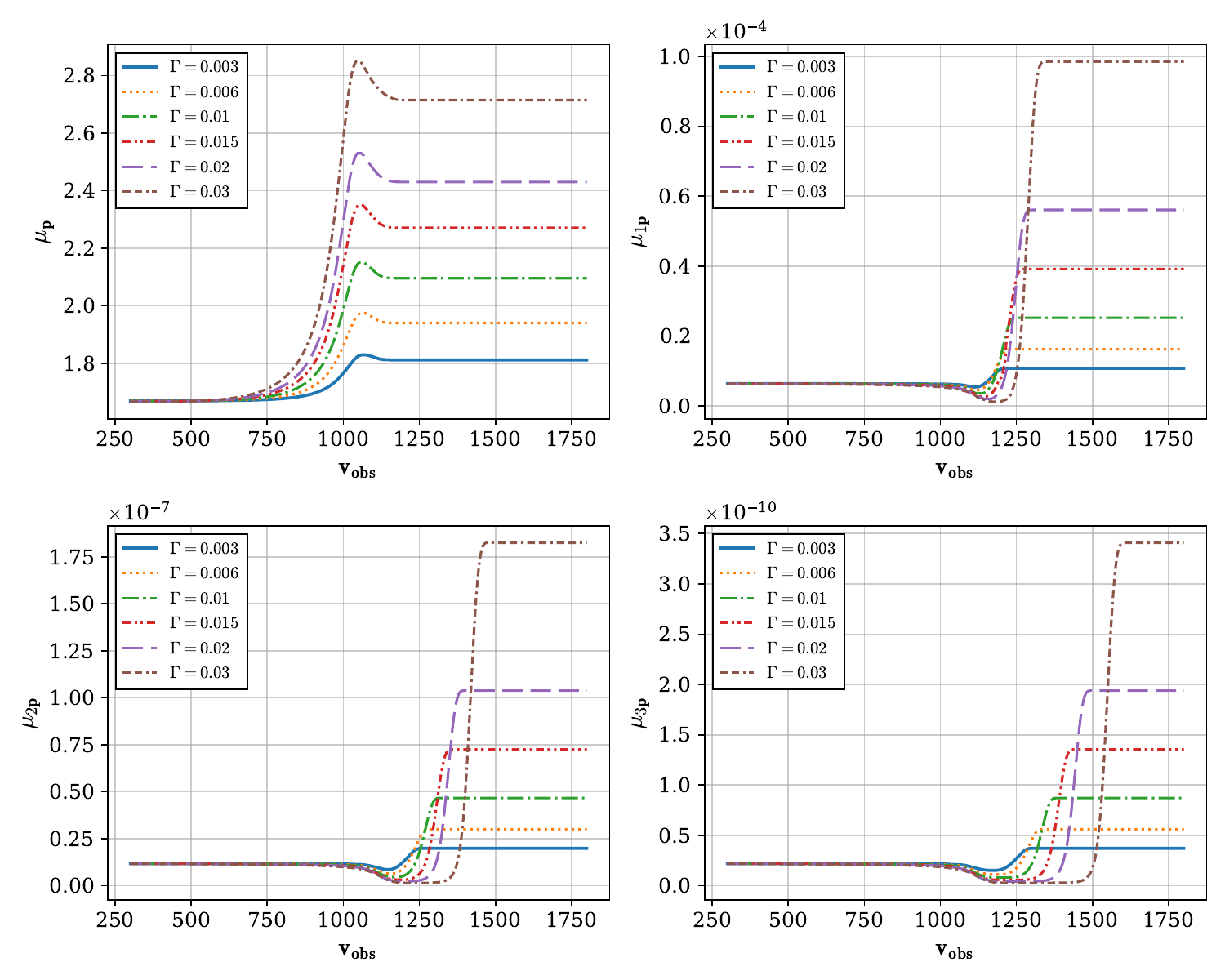}
    \caption{Magnification of the primary and first three relativistic images vs. $v_{\rm obs}$. Each image order undergoes a transient demagnification during mass growth before settling to a brighter, final-mass value — the opposite of what simple mass growth alone would predict. The primary image's magnification curve (top left) tracks the Ricci focusing, confirming the effect is driven by local-matter focusing rather than geometric defocusing alone. For the relativistic images, the dip's onset and depth instead follow $\Delta m$, the fraction of the mass growth each photon faces. The magnitude of the peak in primary, and the dip in relativistic images are both proportional to the accretion rate. }
    \label{fig:mu_vaidya}
\end{figure*}
\section{Photometry} To find the magnification in dynamic spacetimes, we start with the ratio of flux received as:  
\begin{align}
    \mu = \frac{F_l}{F_{ul}} = \frac{ \left(\int I_{\nu} cos \gamma d\Omega \right)_l}{\left(\int I_{\nu} cos \gamma d\Omega \right)_{ul}}
    \label{eq: 2}
\end{align}
where the subscripts $l$ and $ul$ stand for lensed and unlensed (without black hole),$I_{\nu}$ is the specific intensity, and $\gamma$ is the angle between the surface normal and the ray direction. For a small enough source, we can consider $I_{\nu}$ to be constant and hence can be taken outside the integral as: 
\begin{align}
    \mu = \frac{\left(I_{\nu} \Delta \Omega \right)_l}{\left(I_{\nu} \Delta \Omega \right){ul}}
    \label{eq: 3}
\end{align}
The differential amount of energy received and the number of photons can be written as \cite{ribicki}: $dE = I_{\nu}\hspace{0.1cm} dt\hspace{0.1cm} d \nu\hspace{0.1cm}  d\Omega\hspace{0.1cm}  dA\hspace{0.1cm} cos \gamma$ and  $dN = f(\textbf{x},p)\hspace{0.1cm} dV_x\hspace{0.1cm} dV_p = f(x,p)\hspace{0.1cm} dA\hspace{0.1cm} cos \gamma\hspace{0.1cm} dt\hspace{0.1cm} (p^2\hspace{0.1cm} dp\hspace{0.1cm} d \Omega\hspace{0.1cm})$ and since $dE = \nu\hspace{0.1cm} dN$, we get 
\begin{align}
   I_{\nu} = f(\textbf{x}, p)\hspace{0.1cm} \nu^3
    \label{eq: 4}
\end{align} where $f(\textbf{x}, p)$ is the distribution function. Generally, the total bolometric flux is measured, so we need to integrate equation \eqref{eq: 4} to get the total intensity at the observer as
\begin{align}
   I_{o} = \frac{\nu_o^4}{\nu_s^4} I_s
    \label{eq: 5}
\end{align}
where $I_s$ is the intensity at the source, $\nu_o$ and $\nu_s$ are frequencies measured at the observer and source respectively. If both the source and observer of the photon are fixed, then the ratio of the frequency of the photon received at some point $B$ along the trajectory of the receiver, to the frequency of the photon emitted at some point $A$ along source trajectory is given by \cite{hobson2006general}: 
\begin{align}
   \frac{\nu_o}{\nu_s} = \frac{p_0 (B)}{p_0(A)} \sqrt{\frac{g_{00}(A)}{g_{00}(B)}}
    \label{eq: 6}
\end{align}

Thus, the magnification (equation \eqref{eq: 3}) will be given by:
\begin{align}
   \mu = \frac{( \Delta \Omega)_l}{(\Delta \Omega)_{ul}} \frac{\left(\frac{p_0 (O)}{p_0(S)} \right)^4_l \left(\frac{g_{00}(S)}{g_{00}(O)} \right)^2_l}{\left(\frac{p_0 (O)}{p_0(S)} \right)^4_{ul} \left(\frac{g_{00}(S)}{g_{00}(O)} \right)^2_{ul}}
    \label{eq: 7}
\end{align}

\begin{figure*}[htbp]
    \centering
    \includegraphics[width=0.85\textwidth]{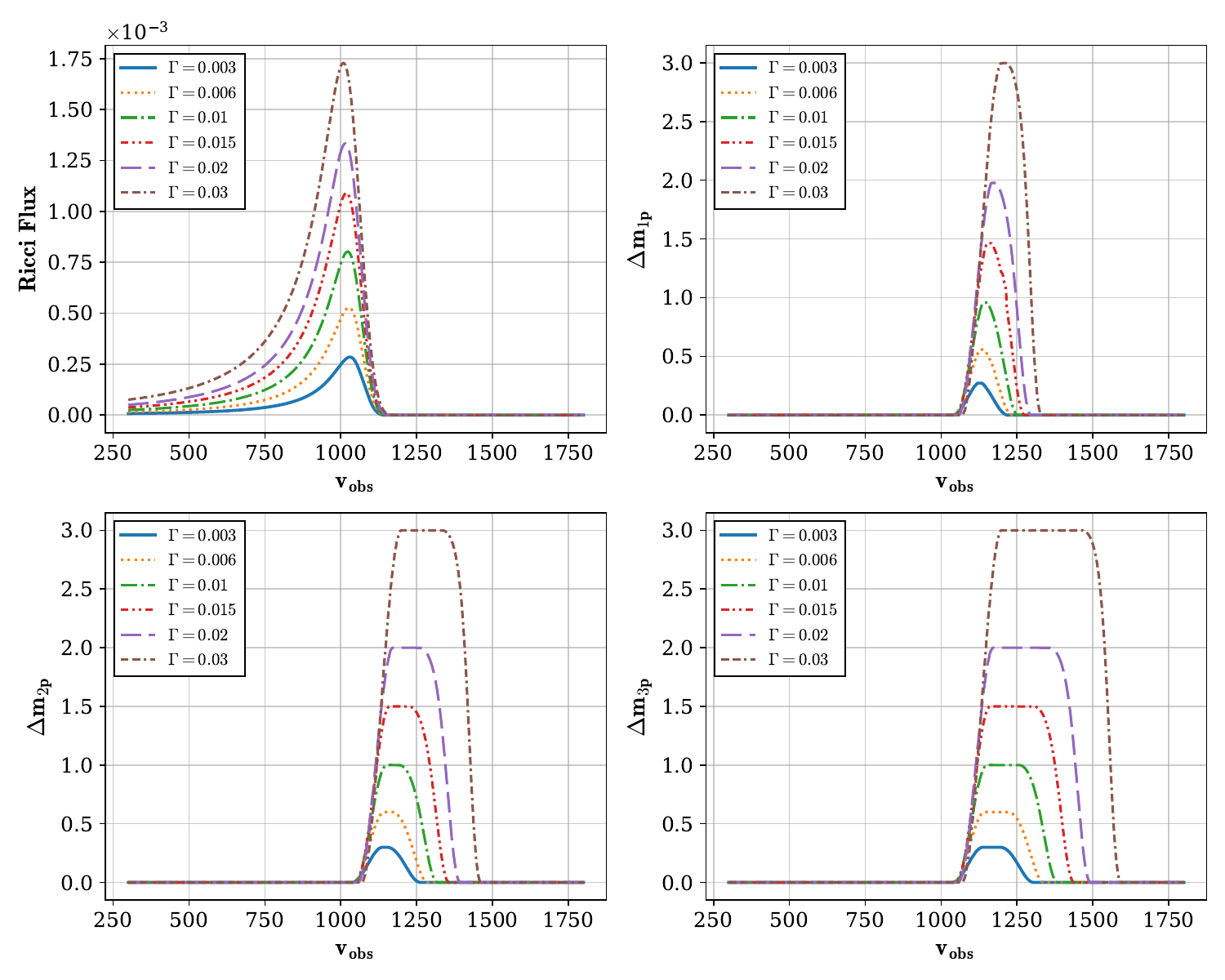}
    \caption{Temporal evolution of Ricci focusing and fractional mass growth. The transient peak in Ricci flux for the primary image diminishes and broadens for progressively slower accretion timescales. In the rapid accretion limit ($\Gamma= 0.03 $), the accretion phase is brief enough that photons of all orders witness the complete mass evolution ($\Delta m = 1$). For more gradual accretion, the mass growth witnessed by the photon becomes a fractional function of its coordinate delay. Higher-order images ($n \ge 2$), which execute additional revolutions around the photon sphere, feature extended strong-field transit times; consequently, they sweep through a larger fraction of the mass growth compared to lower-order images traversing the same slowly accreting background.}
    \label{fig:ricci}
\end{figure*}

The unlensed terms belong to the case when there is no black hole (i.e flat spacetime). Due to their large impact parameter, weak-field images react earlier to the accretion than the strong-field ones. Their final magnitude increased compared to the initial value, which is expected. As seen in equations \eqref{eq: 10} and \eqref{eq: 11}, both the Ricci (due to local matter) and the Weyl term (tidal effects of gravity) are present when light beam is moving in an incoming Vaidya metric. The Ricci focusing (which controls weak field value) becomes maximum at a certain point (top left plot in Figure \ref{fig:ricci}), due to which the weak-field magnification (top left plot in Figure \ref{fig:mu_vaidya}) attains a peak before settling down to the static value. The primary image reached the peak value earlier than the relativistic images, which is a direct consequence of its larger image position. At a certain value of $v_{obs}$, accretion stops, and hence Ricci contributions go to zero, causing the curve to drop. Finally, in the Schwarzschild regime, the curve again flattens out. The time at which the Ricci flux (and thus, the weak-field magnification) starts to increase is inversely proportional to the accretion rate but the peak amplitude is directly proportional to it.  \\
The initial and final regions of the $\mu_{np}$ curves are flat (Figure \ref{fig:mu_vaidya}), as expected. As accretion starts, there is a slight dip in the curves. For $\mu_{1p}$, this dip is followed by an immediate rise in magnification. For higher-order curves, there is an almost flat region after the dip. The extent of this flat region is increasing with increasing order. The value of $v_{obs}$ at which this rise starts is also shifting to the right as we go up the order. The time at which the dip occurs is longer for slower accretion rates but the magnitude of dip is directly proportional to it, across all orders. The flatness after the dip also increases with the accretion rate. For an observer, the time at which the images settle to their final static value is also longer for slower accretion rates. These effects imply that for an observer looking at the screen, every image will seem to be magnified at different times. The image that shows an immediate rise in brightness will be the primary image; after that, the first-order image, and so on. If we construct a complex null tetrad, given by: 
\begin{align}
\label{eq: 8}
     l^a &= (\dot{v}, \dot{r}, 0, \dot{\phi}) = K^a;~
  n^a = \left(0, -\frac{1}{\dot{v}}, 0, 0 \right)\nonumber\\
  m^a &= \frac{1}{\sqrt{2}r} \left(0,-\frac{iL}{\dot{v}},1,i \right);~
  \bar{m}^a = (m^a)^* 
\end{align}
the only non-zero Newman-Penrose scalars which enter Sachs equations are
\begin{equation}
\label{eq: 9}
   \begin{aligned}
     \Psi_0 &= - \frac{3L^2m(v)}{r^5}\\
  \Phi_{00} &= -\frac{m^{\prime}(v)}{r^2}\dot{v}^2 
   \end{aligned}
\end{equation} 
Thus, the corresponding Sachs' equations are:
\begin{align}
  \frac{d \theta}{d \lambda} &= - \theta^2 -|\sigma|^2 - \frac{m^{\prime}(v)}{r^2}\dot{v}^2 
    \label{eq: 10} \\
  \frac{d \vec{\sigma}}{d \lambda} &= - 2 \theta \vec{\sigma} -\frac{3L^2m(v)}{r^5}
    \label{eq: 11}
\end{align}
where $|\sigma|^2 = \sigma_1^2 + \sigma_2^2$. Here, $K^a$ and $L$ are the photon's four-momentum and angular momentum, respectively. The last term in equation \eqref{eq: 10}, arising from the Ricci curvature contribution, directly contributes to the expansion parameter $\theta$ of the beam, whereas the last term in equation \eqref{eq: 11}, arising from the Weyl contribution, contributes to the shearing of the light beam. The magnification of an image (in static spacetime) depends only on the cross-sectional area of the beam received by the observer, which in turn depends on the amount of shearing or expansion the beam has undergone. In case of the metric being time-dependent, following equation \eqref{eq: 7} is a better approach since it involves the required redshift factor. \\
 To understand the reason behind this type of behavior of $\mu_{np}$ curves, from geodesic equations, we find that the change in the energy of photons along their path as:
\begin{align}
     \frac{dE}{d \lambda} = - \frac{1}{2} (\partial_v g_{vv}) (k^v)^2 = - \frac{\dot{m}(v)}{r} (k^v)^2
     \label{eq:12}
\end{align}

During accretion $\dot{m}(v)>0$, thus $\frac{dE}{d \lambda}<0$. Thus, during accretion, the photon will lose energy along its path. After the accretion ends, the energy remains conserved for the remaining path. This energy deficit dictates $\nu_o < \nu_s$, which would imply a decrease in magnification. Let $\frac{\nu_o}{\nu_s} = g$, then since $\mu \propto g^4$, it is straightforward that $\frac{d \mu (v_{obs})}{d v_{obs}} \propto g^3 \frac{dg}{ d v_{obs}}$. If $\Delta m$ is the change in mass that a photon faces during the window of accretion, as seen by the observer, and photons traversing this growing mass must lose more energy, $g$ is a decreasing function of $\Delta m$. Thus $\frac{d \mu}{d v_{obs}} \propto - g^3 \frac{d \Delta m}{d v_{obs}}$. The value of $\Delta m$ for a particular photon depends on the interplay of accretion rate and image order (it decreases with the decrease in accretion rate but increases with image order). From Figure \ref{fig:ricci}, it can be seen that only during rapid accretion $(\Gamma = 0.02, 0.03)$ is the accretion time shorter than the photon traversal time and thus, photons remain in the strong-field region long enough to experience the entire mass change. For more gradual accretion rates, temporal extent of the accretion will be longer than the photon traversal time and thus the mass growth experienced will be fractional. \\
As the accretion starts, slope of the $\Delta m$ curve for the $1p$ photon becomes strictly positive, which along with the small $g^3$ factor would make slope of the magnification plummet, which can be seen in top right plot of Figure \ref{fig:mu_vaidya} as the dip in the magnification curve. At a certain $v_{obs}$, $\Delta m (v)$ is maximum, making the slope of the magnification curve zero. Thus, the curve has a dip, reaches a minimum, and then, as soon as the photon leaves the accretion region, the geometric part of equation \eqref{eq: 7} also contributes and decreases the cross-sectional area of the light beam, which leads to an increase in the magnification value. The same reasoning follows in the case of second and third order photons with two small changes: (a) As we increase the order of the image, the slope of magnification curve decreases, which can be seen in Figure \ref{fig:mu_vaidya}. (b) The large value of $\Delta v$ (as compared to the first-order photon) manifests itself as an almost flat region, which can be seen just after the dip. This almost flat portion is larger in the $\mu_{3p}$ curve as compared to  $\mu_{2p}$, which is expected because the $3p$ photon spends more time revolving around the hole. \\ 
\section{Discussion} This paper develops strong-field gravitational lensing in dynamically evolving spacetimes using a numerical ray-tracing approach. We demonstrate that the mass growth of a black hole leaves distinct, time-dependent imprints on both the astrometry and photometry of lensed background sources. Differential image spacing (DIS) between successive relativistic images does not scale monotonically with the evolving mass of the black hole but exhibits a transient spike dictated by the accretion rate $\Gamma$ and the different coordinate delays of the photons in the dynamical gravitational potential well. While the primary image's magnification is governed by a transient peak in Ricci focusing, the strong-field images experience a temporary demagnification dip that scales directly with the fractional mass growth ($\Delta m$) encountered during their transit. \\
These results directly characterize the strong-field region near the dynamic photon sphere. Because this framework is parameterized purely by the accretion rate $\Gamma$, it is broadly applicable across diverse astrophysical regimes, spanning the rapid super-Eddington phases to the gradual growth of supermassive black holes. The amplitude, timing, and duration of both the astrometric DIS spikes and the photometric dips scale strictly with the accretion rate. We can use accretion to provide a timescale in order to resolve the mass-distance degeneracies inherent in static lensing assumptions, in which relativistic images fix only $M/D_L$. We have three observables: (a) The angular positions of relativistic images, from which the initial and final image positions ($\theta_i$ and $\theta_f$) can be fitted and the minimum impact angle $\theta_{\infty}$ can be found, (b) the time lag $\Delta T$ between arrival of final magnification plateaus of successive image orders, and (c) the 10-90 \% width $W$ of the astrometric transition, which is the same for all orders in our simulation. Instead of the variability of the source (as used in \cite{bozza2004time}), we can use accretion to provide a timescale and find the accretion rate as follows: For strong field images, $\frac{\theta_f}{\theta_i} = \frac{M_2}{M_1}$. In our simulation, $\Delta T = 2\pi D_L \frac{\theta_f}{c} = 2 \pi \frac{3 \sqrt{3} GM_2}{c^3}$(which is the dominant term of static strong-field delay between successive images), which gives $D_L =\frac{c \Delta T}{2 \pi \theta_f}$, independent of the mass, and thus, $M_2 =\frac{c^3 \Delta T}{6 \pi \sqrt{3}G} $. $M_1$ follows from the angular ratio above. Finally, the accretion rate $\Gamma$ requires a fit: Ray tracing calibrates $ \frac{W}{M_1}$ as a function of $\frac{\Gamma}{M_1}$ for the assumed profile, so dividing the observed $W$ by $\frac{GM}{c^3}$ and inverting that relation gives $\frac{\Gamma}{M_1}$ and hence, $\Gamma$. The demonstration of this exercise is left to future work.\\
The same ray-tracing framework applies to outgoing-Vaidya geometries with decreasing m(v), and could serve as the metric-level ingredient for studies of evaporating black holes. A realistic treatment would additionally require the Hawking radiation \cite{hawking_1, hawking_2} and their associated Bremsstrahlung processes \cite{page2008bremsstrahlung}, which lie beyond the present setting. This behavior of time-dependent magnification is an observable for next-generation astronomy, and is intrinsic to the lens itself, not the relative motion between source and lens. While we have considered a spherically symmetric null-dust accretion model, a more involved approach to work in the future would be to take an incoming Kerr-Vaidya model, combined with the matter equations of state, or a complete GRMHD simulation to study the angular momentum transfer, time variations of the asymmetric distortions on the shadow, and the radiative processes involved in the near-horizon region. \\
\textit{Acknowledgments}- Research of AP is supported by the Institute fellowship provided by the Indian Institute of Technology, Delhi. \\

\bibliography{main, references_no_abstracts}

\end{document}